\documentclass{raa}
\usepackage{graphicx}
\usepackage{natbib}
\bibpunct{(}{)}{;}{a}{}{,}
\usepackage{amsmath,amssymb,txfonts}
\usepackage[hidelinks]{hyperref}
\hypersetup{
  pdftitle={Ultraviolet Color-Excess Conversion from GALEX NUV to CSST NUV and u Bands},
  pdfauthor={Haoyang Niu, Jianping Shu, Mingxu Sun, Wenyuan Cui, Yuhui Chen, Jizhao Lv, Dejiang Wang, Xi Wang, Bingbing Wu, Yitong Du}
}

\newcommand{\ebr}{$E(G_{\rm BP}-G_{\rm RP})$}
\newcommand{\enb}{$E({NUV}-G_{\rm BP})$}
\newcommand{\efb}{$E({FUV}-G_{\rm BP})$}
\newcommand{\ebv}{$E(B-V)$}
\newcommand{\rv}{$R_{\rm V}$}
\newcommand{\teff}{$T_{\rm eff}$}
\newcommand{\feh}{$\rm [Fe/H]$}
\newcommand{\logg}{${\rm log}\,g$}
\newcommand{\uvwa}{$uvw1$}
\newcommand{\uvmb}{$uvm2$}
\newcommand{\uvwb}{$uvw2$}
\newcommand{\av}{$A_{\rm V}$}

\begin{document}

\headnote{\small Accepted for publication in Research in Astronomy and Astrophysics}
\title{Ultraviolet Color-Excess Conversion from GALEX $NUV$ \mbox{to CSST $NUV$ and $u$ Bands}}

 \author{Haoyang Niu\ensuremath{^{\star}}%
    \inst{1}
    \and
    Jianping Shu\ensuremath{^{\star}}
    \inst{1}
    \and
    Mingxu Sun%
    \inst{1}
    \and
    Wenyuan Cui%
    \inst{1}
    \and
    Yuhui Chen%
    \inst{1}
    \and
    Jizhao Lv%
    \inst{1}
    \and
    Dejiang Wang%
    \inst{1}
    \and
    Xi Wang%
    \inst{1}
    \and
    Bingbing Wu%
    \inst{1}
    \and
    Yitong Du%
    \inst{1}
    }
    {\renewcommand{\thefootnote}{\ensuremath{\star}}\footnotetext[1]{These authors contributed equally to this work.}}
    \institute{$^{1}${School of Physics, Hebei Key Laboratory of Photophysics Research and Application, Hebei Normal University, Shijiazhuang 050024, People's Republic of China}; {\it mxsun@hebtu.edu.cn; cuiwenyuan@hebtu.edu.cn}
        }

\abstract{
{This study establishes ultraviolet (UV) color-excess conversion relations from the GALEX near-ultraviolet ($NUV$) band to the $NUV$ and $u$ bands of the China Space Station Telescope (CSST), and applies these relations to the GALEX $NUV$ color-excess data published by Yang et al. (2025).} This dataset is currently one of the largest UV color-excess catalogs available and has been extensively validated. Unlike purely simulated approaches, these observed data provide empirical UV extinction information from real stellar sightlines. {Furthermore, we calculate the color-excess coefficient as a function of stellar parameters and line-of-sight extinction, accounting for effective-wavelength shifts in broadband photometry.} Based on these theoretical color-excess coefficients, we convert the GALEX $NUV$ color-excess data into UV color-excess information for the CSST $NUV$ and $u$ bands. This study ultimately obtains UV color-excess estimates for 11,158,600 stellar records in the CSST $NUV$ and $u$ bands, with typical propagated uncertainties of approximately 0.133 mag and 0.086 mag, respectively, and constructs high-resolution UV color-excess maps based on these data. {This work provides an empirical UV extinction reference for future CSST observations of GALEX-matched sources and a dynamic color-excess conversion framework that can also support estimates for other photometric bands.}
\keywords{dust, extinction --- ultraviolet: ISM --- methods: data analysis}
}

\authorrunning{Niu et al. }%

\titlerunning{Color-excess conversion from GALEX to CSST}%

\vspace*{0pt}
\maketitle

\section{Introduction} \label{sec:intro}

Interstellar dust grains absorb and scatter starlight, significantly altering the observed brightness and colors of celestial objects. Accurate extinction correction is therefore essential for recovering the intrinsic properties of {astronomical sources}. {For Galactic sources, it is crucial for determining stellar parameters, distances, and star formation histories, while Galactic foreground extinction also affects observations of extragalactic objects, including galaxies, quasars, and transients.} In the ultraviolet (UV) band, the extinction effect of dust is substantially stronger than in the optical band. For a total-to-selective extinction ratio of \rv = 3.1, the UV extinction is approximately three times that in the optical \citep{Mathis1990}. Consequently, precise UV extinction correction is particularly important for UV observations, especially for next-generation facilities such as the China Space Station Telescope (CSST) \citep{Gong2025}.

Extinction correction is primarily performed using extinction maps, with the extinction law serving to convert the correction to the required wavelength bands. Since \citet{SFD1998} constructed the all-sky dust reddening map based on far-infrared dust emission, numerous studies have developed extinction maps ranging from two-dimensional to three-dimensional and from the Galactic disk to the halo (\citet{chen2014}; \citet{green2015}; \citet{Green2019}; \citet{lallement2022}; \citet{Guo2021}; \citet{wang2025}, among others). However, all of the above extinction maps were derived using infrared and optical data, which cannot fully capture the complexity of UV extinction. The Galaxy Evolution Explorer (GALEX) mission \citep{GALEX2005} has provided an excellent platform for UV extinction research. \citet{sun2018} obtained UV color excess measurements for tens of thousands of stars based on GALEX, LAMOST, and APASS data. Building on this work, \citet{sun2021} further incorporated Gaia optical photometry and expanded the UV color excess sample to about one million stars, constructing a UV extinction map covering about one-third of the sky. \citet{Yang2025} comprehensively utilized spectroscopic survey data from LAMOST, GALAH, and APOGEE, as well as stellar parameters derived from Gaia XP spectra by \citet{Zhang2023}, combined with UV photometry from GALEX and the Swift Ultraviolet/Optical Telescope (Swift/UVOT; \citealt{Roming2005}) and optical photometry from Gaia, increasing the $NUV$ color excess measurements to approximately 11.6 million stars, the largest UV color excess catalog currently available. These data have been rigorously validated and extend the sky coverage of the UV extinction map to about two-thirds of the sky. These large-scale UV color excess data provide a crucial observational foundation for UV extinction correction. Unlike purely simulated color excesses, which rely on adopted model assumptions, the observed GALEX $NUV$ color excesses {provide empirical UV extinction constraints along the sampled stellar sightlines}. This empirical basis is particularly valuable for {estimating CSST UV color excesses for GALEX-matched stars}, as it incorporates observed UV reddening information that is difficult to reproduce with simulations alone.

Beyond the construction of extinction maps, the extinction law itself also exhibits spatial variations that are crucial for understanding dust properties and for accurate extinction correction. Early studies of UV extinction laws primarily focused on determining the average all-sky extinction law (\citet{sun2018} derived \rv = 3.35; \citet{Fang2023} obtained \rv = 3.0). Owing to the availability of current large-scale surveys, constructing high-precision maps of the \rv\ distribution has become feasible. \citet{Schlafly2016} used APOGEE spectroscopy and optical-to-near-infrared photometry from PS1, 2MASS, and WISE to obtain \rv\ for approximately 37,000 stars and constructed an \rv\ distribution map of the nearby Galactic disk within 4 kpc. \citet{ZYC23}, based on LAMOST spectroscopy and optical-to-mid-infrared color excess measurements from PS1, Gaia, SDSS, 2MASS, and WISE, obtained \rv\ for about three million stars and constructed a two-dimensional \rv\ map covering the LAMOST footprint at a resolution of approximately 27.5 arcminutes. \citet{ZG25} used near-to-mid-infrared photometry from 2MASS and WISE combined with Gaia XP spectra to obtain \rv\ for 130 million stars, achieving the first three-dimensional mapping of \rv\ in the Milky Way and two-dimensional mapping in the Large and Small Magellanic Clouds. All of the above studies were conducted using optical and infrared data. Because UV extinction is more sensitive to the small-grain component of dust, the UV band provides a complementary perspective. Unlike previous studies that derived \rv\ from infrared and optical data, \citet{Yang2025} used UV multi-band photometry from GALEX and Swift/UVOT, combined with Gaia optical data, to obtain \rv\ values for a large number of stars and constructed an all-sky two-dimensional \rv\ distribution map. These \rv\ values provide {UV-observation-based constraints on the extinction law}. {Furthermore, the differences between UV-derived and optical/infrared-derived \rv\ values suggest that a single \rv\ parameter may not fully describe extinction behavior across the UV, optical, and infrared wavelength ranges.}

In broadband photometry, the effective wavelength shift is a critical issue that cannot be ignored. The effective wavelength of a filter is not constant but varies with both the stellar type and the line-of-sight extinction. On the one hand, different stellar types have significantly different intrinsic spectral energy distributions, leading to different effective wavelengths for the same filter. On the other hand, interstellar dust extinguishes short-wavelength light more strongly than long-wavelength light, causing the spectral energy distribution to redden as starlight passes through dust, shifting the effective wavelength toward longer wavelengths. Recent studies, including \citet{Wang2019}, \citet{Li2023}, \citet{Zhang2023}, and \citet{Yang2025}, have demonstrated that the effective wavelength shift affects the determination of color excess ratios. Specifically, \citet{Wang2019} calibrated the curvature of color excess ratios by simulating extinction tracks, improving the measurement precision to better than 0.015. \citet{Li2023} performed curvature corrections for different spectral types of stars, effectively eliminating systematic biases of color excess ratios with temperature. \citet{Yang2025} significantly improved the linear relationship between UV and optical color excess ratios through effective wavelength correction in their analysis of tens of millions of UV color excess measurements. These studies indicate that accounting for the effective wavelength shift is essential for achieving high-precision color excess ratios. For the CSST UV bands, given the differences in filter response compared to GALEX and the broader coverage of stellar parameter space in the CSST observations, the effective wavelength shift is equally significant and must be explicitly considered in the color-excess conversion.

The China Space Station Telescope (CSST; \citet{Gong2025}) is China's first large-scale space-based UV-optical survey facility, known for its unique advantages such as a wide field of view, high precision, and multi-band observations. CSST offers two UV bands, CSST $NUV$ (252--321 nm) and CSST $u$ (321--401 nm), whose wavelength coverage differs from that of the GALEX $NUV$ band (with a nominal effective wavelength of 2310 \AA{}). {Although future CSST multi-band photometry will enable direct determinations of stellar extinction, existing GALEX $NUV$ color-excess measurements can provide preliminary extinction references for the CSST UV bands.} {This study aims to establish dynamic color-excess conversion relations from GALEX $NUV$ to CSST $NUV$ and $u$ bands, and to provide preliminary UV color-excess estimates for future CSST observations based on existing GALEX measurements.} {Rather than treating the color-excess coefficient as a fixed constant, we calculate it as a function of stellar parameters and line-of-sight extinction, accounting for effective-wavelength shifts in broadband photometry.} Using the GALEX $NUV$ color-excess data provided by \citet{Yang2025}, combined with theoretical stellar spectra from the ATLAS9 models and the transmission curves of the GALEX and CSST UV filters, we model the effective wavelength shift to derive theoretical color-excess conversion coefficients for the CSST $NUV$ and $u$ bands relative to the GALEX $NUV$ band. These coefficients are then used to convert the GALEX $NUV$ color-excess data into corresponding UV color-excess estimates for the CSST bands. We examine the resulting color-excess estimates and construct UV color-excess maps for the CSST $NUV$ and $u$ bands based on these data. {This work provides an empirical UV extinction reference for GALEX-matched stars prior to CSST observations, while the dynamic color-excess conversion method can potentially be extended to other photometric bands.} Section 2 describes the data used in this study. Section 3 details the calculation method for effective wavelengths and the construction of the color-excess coefficient tables. Section 4 presents the derived color-excess information and UV color-excess maps for CSST.

\section{Data}\label{sec:dat}

{This study aims to establish ultraviolet color-excess conversion relations from the GALEX $NUV$ band to the CSST $NUV$ and $u$ bands and apply these relations to the GALEX $NUV$ color-excess data provided by \citet{Yang2025}.} To achieve this, we integrate the filter transmission curves of the GALEX $NUV$, CSST $NUV$, and CSST $u$ bands with the ATLAS9 theoretical stellar spectral energy distributions. By accounting for the effective wavelength shift in broadband photometry, we convert the UV color excess information to the CSST $NUV$ and CSST $u$ bands. The following sections describe the main data components used in this study.

\subsection{GALEX \texorpdfstring{$NUV$}{NUV} Color Excess Data}

The ultraviolet color excess data used in this work are obtained from \citet{Yang2025}\footnote{\url{https://nadc.china-vo.org/res/r101816/}}. This dataset integrates stellar parameters from spectroscopic surveys (LAMOST, GALAH, APOGEE) and \citet{Zhang2023} derived from Gaia XP spectra, along with ultraviolet and optical photometric data from GALEX, Swift/UVOT, and Gaia. By combining the blue-edge method with machine learning techniques, this work has measured optical color excess \ebr\ for over 92 million stars (uncertainty 0.01 mag), GALEX $NUV$ color excess \enb\ for over 11.6 million stars (uncertainty 0.21 mag), GALEX $FUV$ color excess \efb\ for 65,531 stars (uncertainty 0.30 mag), and Swift/UVOT ultraviolet color excess \uvwa, \uvmb, \uvwb\ for 336,000, 138,000, and 253,000 stars, respectively (uncertainties ranging from 0.19 to 0.24 mag). This dataset is the largest UV color excess catalog currently available and has been rigorously validated. The present work uses these GALEX $NUV$ color excess measurements as the empirical foundation for obtaining color excess information in the CSST ultraviolet bands. In addition, this work also uses the optical color excess \ebr\ from this dataset to derive the line-of-sight extinction toward stars, as well as the {UV-derived \rv\ values matched to these stars} to determine the extinction law. Since sources with effective temperatures above 9000 K in the \citet{Yang2025} catalog are sparsely distributed (only 82 sources), we adopt sources with \teff\ in the range of 4500 K to 9000 K from the original catalog. This yields a total of 11,158,600 catalog records used in this study.

\subsection{CSST}

The China Space Station Telescope (CSST, \cite{Gong2025}) is a next-generation large-scale space optical astronomical facility scheduled for launch by China. A key characteristic of the CSST is its exceptionally large field of view, reaching 1.72 square degrees, while maintaining superb image quality with a spatial resolution finer than 0.15 arcseconds. The telescope's astrometry precision is anticipated to reach the {milliarcsecond level}, and its shear calibration accuracy for weak gravitational lensing measurements is expected to achieve a precision on the order of one-thousandth. The spectral resolution for its slitless spectroscopy mode is greater than 200. The photometric system of the CSST main survey camera encompasses seven broad bands {\citep{CSST2018}}, providing continuous coverage from the near-ultraviolet to the near-infrared. These bands are designated as $NUV$ (252-321 nm), $u$ (321-401 nm), $g$ (401-547 nm), $r$ (547-692 nm), $i$ (692-842 nm), $z$ (842-1080 nm), and $y$ (927-1100 nm).

\subsection{Filter Transmission Curves}

\begin{figure}
  \centering
  \includegraphics[width=0.8\linewidth]{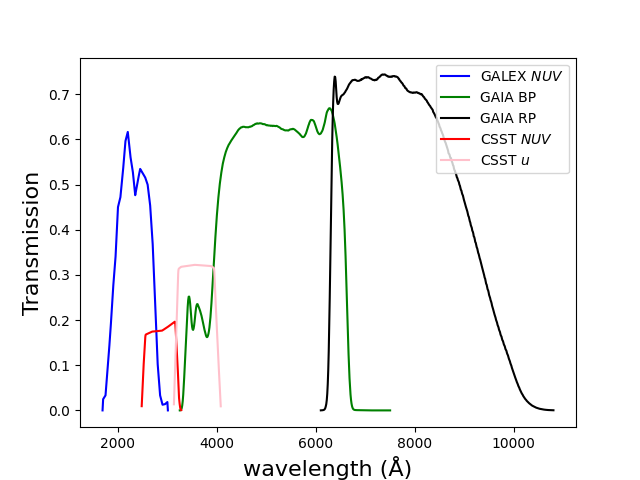}
  \caption{Filter transmission curves for GALEX $NUV$ (blue), Gaia BP (green), Gaia RP (black), CSST $NUV$ (red), and CSST $u$ (pink).}
  \label{fig:filters}
\end{figure}

For broadband photometry, the effect of effective wavelength shift cannot be ignored, and it is necessary to obtain the effective wavelength information for different stars through the convolution of filter transmission curves with stellar spectral energy distributions. The filter transmission data for CSST, GALEX and Gaia used in this work are obtained from the SVO Filter Profile Service\footnote{\url{https://svo2.cab.inta-csic.es/theory/fps3/}}. Figure~\ref{fig:filters} shows the transmission curves of the CSST $NUV$ and u band filters, the GALEX $NUV$ filter, and the Gaia BP and RP filters.

\subsection{Stellar Atmospheric Models}

The stellar spectral energy distributions used in this work are taken from the ATLAS9 model atmosphere grid (\cite{castelli2003})\footnote{\url{http://svo2.cab.inta-csic.es/theory/newov2/index.php?models=Kurucz2003all}}. The ATLAS9 model grid was constructed using updated opacity distribution functions (ODFs) incorporating revised solar abundances (\cite{Grevesse1998}), TiO molecular line lists (\cite{Schwenke1998}), H$_2$O molecular lines, and HI-H$^+$ quasi-molecular absorption data. The grid covers effective temperatures from 3500 K to 50,000 K, surface gravity logarithms from 0.0 to 5.0 dex, and includes a range of metallicities. These data are publicly available through an online database, serving as a fundamental tool for subsequent research in stellar physics, galaxy evolution, and other fields. Based on the ATLAS9 stellar atmosphere model grid, we generate theoretical spectral energy distributions covering different effective temperatures ($T_{\rm eff}$), surface gravities (${\rm log}\,g$), and metallicities ($\rm [Fe/H]$).

\section{Method}\label{sec:method}

\subsection{Effective Wavelength Convolution}

Different stars exhibit different spectral energy distributions. Consequently, when observing with a broadband filter of a given telescope, the corresponding effective wavelength varies with stellar type. Furthermore, when starlight passes through dust, the wavelength-dependent extinction alters the spectral energy distribution, leading to a shift in the effective wavelength. In recent years, studies such as \citet{Wang2019}, \citet{Li2023}, \citet{Zhang2023}, and \citet{Yang2025} have demonstrated that the effective wavelength shift in broadband photometry affects the determination of color excess ratios. To address this issue, this study establishes an effective wavelength grid based on the ATLAS9 stellar atmosphere models, the filter transmission curves of different telescopes, and the optical color excess \ebr\ and \rv\ values provided by \citet{Yang2025}. For stars lacking \rv\ measurements (typically those with \ebv\ $<$ 0.1 mag), we adopt \rv = 3.1. The detailed procedure is as follows.

First, according to the parameter coverage of the \citet{Yang2025} data, we generate theoretical spectral energy distributions from the ATLAS9 stellar atmosphere model grid, covering a range of effective temperatures (\teff, range 4500K--9500K, step 250K), surface gravities (\logg, range 0--5, step 0.5), and metallicities (\feh, range -2--0.5, step 0.5). Each spectrum is numerically convolved with the transmission curves of the CSST $NUV$, CSST $u$, GALEX $NUV$, Gaia BP, and Gaia RP filters. The effective wavelength is calculated using the general formula that accounts for extinction:

$$\lambda_{\rm{eff}} = \frac{\int \lambda T(\lambda) F(\lambda) e^{-A(\lambda)/1.086} d\lambda}{\int T(\lambda) F(\lambda) e^{-A(\lambda)/1.086} d\lambda}$$

where $F(\lambda)$ is the stellar spectral energy distribution, $T(\lambda)$ is the filter transmission curve, and $A(\lambda)$ is the interstellar extinction at each wavelength.

For each star in the \citet{Yang2025} catalog, we first match its stellar parameters (\teff, \logg, \feh) to the nearest grid point in the ATLAS9 model grid to determine its theoretical spectral energy distribution. The extinction $A(\lambda)$ for the star is then calculated using the \citet{Fitzpatrick1999} (F99) extinction law, combined with its \av\ and \rv\ values. Here, \av\ is obtained as the product of \rv\ and \ebv, and \ebv\ is derived from \ebr\ using the dynamic conversion coefficients provided by \citet{ZhangRuoyi2023}\footnote{\url{http://github.com/vnohhf/extinction_coefficient}}, which fully account for the effect of effective wavelength shift. For sources with negative \ebr\ values, we set them to 0.001 mag before conversion. Using the above method, we compute the effective wavelengths for each star in the \citet{Yang2025} color excess catalog, for the GALEX $NUV$, CSST $NUV$, CSST $u$, Gaia BP, and Gaia RP bands.

\subsection{Derivation of Theoretical Color Excess Ratios}

\citet{Yang2025} demonstrated that correcting the observed effective wavelength back to the static wavelength for stars with similar temperatures significantly improves the linear relationship between UV and optical color excess ratios, confirming that the effective wavelength shift must be taken into account. Adopting this principle, we incorporate the effects of stellar parameters and line-of-sight extinction simultaneously, allowing the color excess ratio to naturally reflect the actual conditions of each star.

Based on the F99 extinction law, the extinction $A(\lambda)$ for each band can be obtained using the effective wavelengths of the GALEX $NUV$, CSST $NUV$, CSST $u$, Gaia BP, and Gaia RP bands, along with the \av\ and \rv\ values for each source. The UV color excess for the GALEX $NUV$, CSST $NUV$, and CSST $u$ bands can then be calculated as:

$$E(\lambda - G_{\rm BP}) = A(\lambda) - A(G_{\rm BP})$$

Based on these calculations, the color excess ratios between the CSST $NUV$ and CSST $u$ bands and the GALEX $NUV$ band can be derived. The theoretical color excess ratios $k_{NUV}$ and $k_u$ are calculated as follows:

$$k_{NUV} = \frac{E({NUV}-G_{\rm BP})_{\rm{CSST}}}{E({NUV}-G_{\rm BP})_{\rm{GALEX}}}$$
$$k_{u} = \frac{E(u-G_{\rm BP})_{\rm{CSST}}}{E({NUV}-G_{\rm BP})_{\rm{GALEX}}}$$

These color excess ratios depend on stellar parameters (\teff, \logg, \feh) and line-of-sight extinction \av, thus naturally incorporating the effective wavelength shift. They can be used to convert the UV color excess information from the GALEX $NUV$ band to the CSST $NUV$ and CSST $u$ bands.

\subsection{CSST UV Color Excess Conversion and Error Analysis}\label{sec:conversion_mc}

As described above, the UV color excess information for the CSST $NUV$ and CSST $u$ bands can be obtained by multiplying the GALEX $NUV$ band UV color excess by the corresponding color excess ratios. The expressions are as follows:

$$E({NUV}-G_{\rm BP})_{\rm{CSST}} = k_{NUV} \times E({NUV}-G_{\rm BP})_{\rm{GALEX}}$$
$$E(u-G_{\rm BP})_{\rm{CSST}} = k_{u} \times E({NUV}-G_{\rm BP})_{\rm{GALEX}}$$

In addition, we estimated the uncertainties of the CSST UV color excess for each source using the Monte Carlo method. For a given source, we performed 1000 random samplings based on its stellar parameters (\teff, \logg, \feh) and their associated uncertainties, the optical color excess \ebr\ and its uncertainty, the \rv\ value and its uncertainty, and the GALEX $NUV$ color excess $E({NUV}-G_{\rm BP})_{\rm{GALEX}}$ and its uncertainty. For stars without \rv\ measurements, we adopted a representative value of 3.1, and assigned the median \rv\ uncertainty of stars with \ebv\ in the range of 0.1--0.15 mag as their uncertainty. Using the simulation results, we calculated the uncertainties of the CSST UV color excess.

\section{Results And Discussion}\label{sec:results}

In this work, we have calculated the effective wavelengths for 11,158,600 stars, derived the UV color excess ratios between the GALEX $NUV$ band and the CSST $NUV$ and $u$ bands, and obtained the converted CSST UV color excesses. The resulting CSST UV color excess catalog is publicly available at \url{https://nadc.china-vo.org/res/r101864/}. The underlying GALEX $NUV$ color excess data are from \citet{Yang2025} and can be accessed at \url{https://nadc.china-vo.org/res/r101816/}. These results fully account for the effects of stellar parameters and line-of-sight extinction variations on the effective wavelength shift in broadband photometry.

\subsection{Effective Wavelength Variation}%

\begin{figure}[htbp]
  \centering
  \includegraphics[width=1\linewidth]{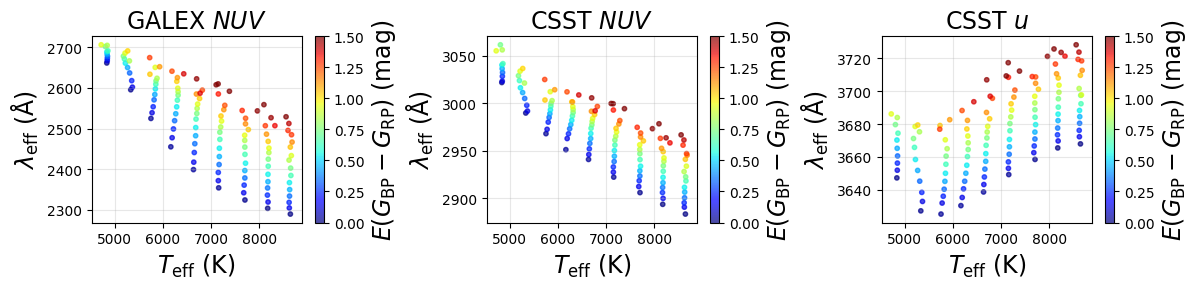}\par
  \includegraphics[width=1\linewidth]{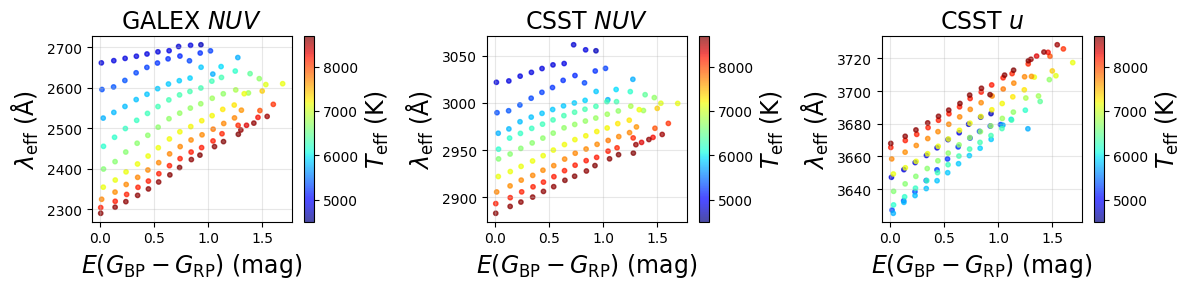}
  \caption{Variation of effective wavelengths in the GALEX $NUV$, CSST $NUV$, and CSST $u$ bands with \teff\ (upper panel) and \ebr\ (lower panel). The color bar in the upper panel represents \ebr, and that in the lower panel represents \teff. Each data point is the median effective wavelength within bins of \teff\ (500 K interval) and \ebr\ (0.1 mag interval).}
  \label{fig:eff}
\end{figure}

To clearly illustrate the variation of the effective wavelength ($\lambda_{\rm eff}$) with \teff\ and \ebr\ for the sources in this work, we computed the median $\lambda_{\rm eff}$ in bins of 500 K in \teff\ and 0.1 mag in \ebr, as shown in Figure~\ref{fig:eff}. For the GALEX $NUV$ and CSST $NUV$ bands, the effective wavelength shifts toward shorter wavelengths with increasing effective temperature. The GALEX $NUV$ band covers an effective wavelength range of approximately 2700~\AA\ to 2300~\AA, while the CSST $NUV$ band ranges from approximately 3050~\AA\ to 2850~\AA. In contrast, the CSST $u$ band has a longer effective wavelength and exhibits a non-monotonic temperature dependence: it decreases with increasing temperature up to around 5800--6000~K, and then increases beyond that. The effective wavelength of the CSST $u$ band varies within approximately 3620~\AA\ to 3740~\AA, with a smaller amplitude. A selection effect is also present in our observed sources: stars with high line-of-sight extinction tend to have higher effective temperatures, since only brighter stars can be observed through larger amounts of extinction.

The three UV bands are less sensitive to \ebr\ than to \teff, and all exhibit an increase in effective wavelength with increasing \ebr. At similar temperatures, the variation in effective wavelength for the two CSST UV bands is primarily on the order of several tens of \AA, while the GALEX $NUV$ band shows a larger variation, typically between 100 and 200 \AA. This indicates that stellar type is the dominant factor driving the effective wavelength shift, while line-of-sight extinction variations play a secondary but non-negligible role. Furthermore, for the GALEX $NUV$ and CSST $NUV$ bands, the variation of effective wavelength with \ebr\ is more pronounced for hot stars than for cool stars. Overall, compared with the $NUV$ bands, the CSST $u$ band exhibits weaker sensitivity to both \teff\ and \ebr, along with a smaller variation amplitude.

In summary, all three UV bands show systematic variations of effective wavelength with \teff\ and \ebr. Adopting a fixed effective wavelength may introduce systematic errors in extinction estimates. This result demonstrates that the effective wavelength shift effect in broadband UV photometry is substantial and must be taken into account for high-precision extinction correction.

\subsection{Color Excess Ratio Variation}%

\begin{figure}
  \centering
  \includegraphics[width=1\linewidth]{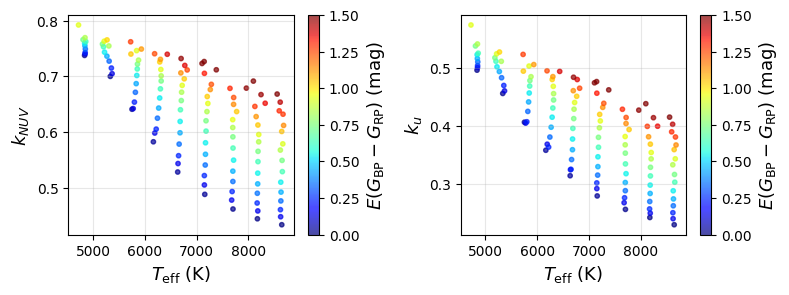}\par
  \includegraphics[width=1\linewidth]{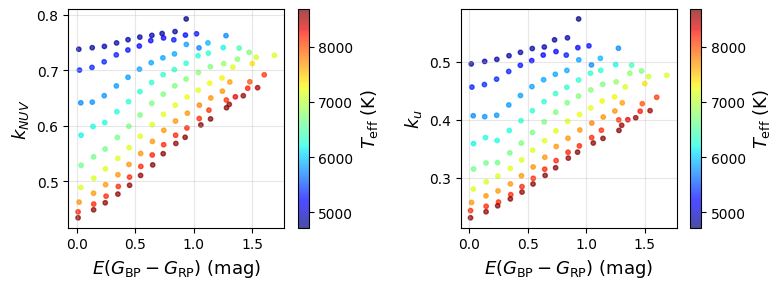}
  \caption{Variation of the color-excess ratios $k_{NUV}$ and $k_u$ with \teff\ (upper panel) and \ebr\ (lower panel). The color bar in the upper panel represents \ebr, and that in the lower panel represents \teff. Each data point is the median color-excess ratio within bins of \teff\ (500 K interval) and \ebr\ (0.1 mag interval).}
  \label{fig:ratios}
  \end{figure}

Figure~\ref{fig:ratios} presents the median color excess ratios $k_{NUV}$ and $k_u$ as functions of \teff\ and \ebr, binned by intervals of \teff\ and \ebr. The overall ranges of $k_{NUV}$ and $k_u$ are approximately 0.40--0.80 and 0.20--0.60, respectively. Both ratios decrease with increasing \teff. Specifically, $k_{NUV}$ decreases from about 0.75--0.80 at around 4500~K to roughly 0.40--0.70 at around 9000~K, while $k_u$ exhibits a similar trend, declining from approximately 0.50--0.60 at 4500~K to about 0.20--0.40 at 9000~K. These results demonstrate a clear dependence of both color excess ratios on \teff.

Regarding the dependence on \ebr, both color excess ratios increase with increasing \ebr. For stars with similar temperatures, $k_{NUV}$ and $k_u$ vary by approximately 0.05--0.25 and 0.05--0.2, respectively. These results indicate that both stellar parameters and line-of-sight extinction affect the color excess ratios, and neither can be neglected, with \teff\ playing a more significant role than \ebr.

In summary, the effective wavelength shift has a significant impact on the color excess ratios. Neglecting this effect may introduce systematic errors when using fixed theoretical color excess ratios, thereby affecting the accuracy of the CSST UV color excess conversion. Therefore, the UV color excess ratios established in this work, which account for both stellar parameters and line-of-sight extinction, provide a more reliable basis for CSST UV color excess conversion.

\subsection{CSST UV Color Excess}

\subsubsection{Characteristics of CSST UV Color Excess}

Based on the above discussion, for the 11,158,600 sources in \citet{Yang2025}, the GALEX $NUV$ color excess $E({NUV}-G_{\rm BP})_{\rm{GALEX}}$ can be converted into the CSST UV color excesses $E({NUV}-G_{\rm BP})_{\rm{CSST}}$ and $E(u-G_{\rm BP})_{\rm{CSST}}$ using the corresponding color excess ratios $k_{NUV}$ and $k_u$. It is worth noting that due to measurement uncertainties, the GALEX $NUV$ color excesses in \citet{Yang2025} contain some negative values. These negative values still hold certain value for applications such as constructing extinction maps, where the typical extinction in a given pixel is derived from a sample of stars. In this work, we choose to retain these negative values, which consequently results in a certain number of negative CSST UV color excesses in our results. When performing extinction correction for individual sources, these negative values can be set to values near 0 mag.

\begin{figure}
  \centering
  \includegraphics[width=1\linewidth]{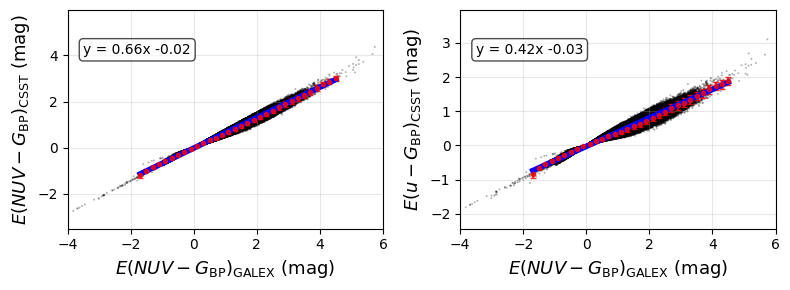}
  \caption{Relationship between the converted CSST color excesses ($E(NUV-G_{\rm BP})_{\rm CSST}$ and $E(u-G_{\rm BP})_{\rm CSST}$) and the original GALEX $NUV$ color excess $E(NUV-G_{\rm BP})_{\rm GALEX}$. The red dots represent the median values within bins of 0.2 mag in $E(NUV-G_{\rm BP})_{\rm GALEX}$, and the blue lines show the best-fit linear relations, with fitting functions $y = 0.66x - 0.02$ and $y = 0.42x - 0.03$, respectively.}
  \label{fig:excess}
\end{figure}

Figure~\ref{fig:excess} shows the relationship between the converted CSST color excesses ($E({NUV}-G_{\rm BP})_{\rm{CSST}}$ and $E(u-G_{\rm BP})_{\rm{CSST}}$) and the original GALEX $NUV$ color excess $E({NUV}-G_{\rm BP})_{\rm{GALEX}}$. A clear positive correlation is observed. The best-fit linear relations for the CSST $NUV$ and CSST $u$ bands have slopes of approximately 0.66 and 0.42, respectively, with intercepts of about $-0.02$ and $-0.03$ mag, respectively. Furthermore, the color excess conversion coefficients vary with extinction, partly due to extinction-induced effective wavelength shifts. Meanwhile, at a given GALEX $NUV$ color excess, some scatter remains in the converted CSST UV color excesses, reflecting the additional dependence on stellar parameters. These results illustrate the importance of accounting for effective wavelength shifts associated with both stellar parameters and extinction in the color excess conversion.

{To assess the applicability of our results to future CSST stellar samples, we simulated GALEX and CSST $NUV$ AB magnitudes using the Gaia XP-based catalog of \citet{ZG25}. Among stars with $4500\leq T_{\rm eff}\leq9000$ K and CSST $NUV<25.4$ mag \citep{Gong2025}, approximately 20.22\% also satisfy GALEX $NUV<20.8$ mag \citep{Morrissey2007}. Within the selected parent sample, this fraction increases from 3.14\% at 4500--5000 K to 67.50\% at 8500--9000 K. GALEX observations thus preferentially cover hotter, UV-brighter stars. For stars within this temperature range with GALEX $NUV$ color-excess measurements and the required stellar parameters, we provide CSST $NUV$ and $u$ color-excess estimates constrained by observed UV reddening before CSST observations. These estimates can also serve as a reference for comparison with future extinction measurements based on CSST data.}

\subsubsection{Parameter Dependence and Propagated Uncertainty}\label{sec:uncertainty}

\begin{figure}
  \centering
  \includegraphics[width=1\linewidth]{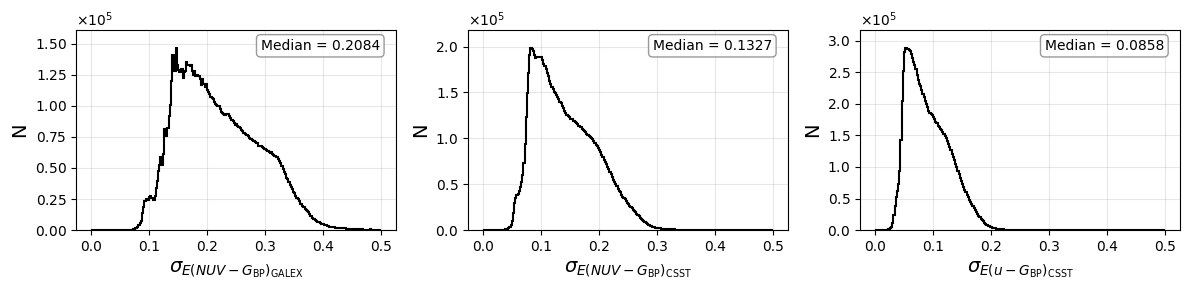}
  \caption{Distributions of the uncertainties in the original GALEX $NUV$ color excesses $\sigma_{E(NUV-G_{\rm BP})_{\rm GALEX}}$ (left) and the converted CSST color excesses $\sigma_{E(NUV-G_{\rm BP})_{\rm CSST}}$ (middle) and $\sigma_{E(u-G_{\rm BP})_{\rm CSST}}$ (right). The median values are indicated in the upper right corners of each panel.}
  \label{fig:errors}
\end{figure}

{To estimate the uncertainties propagated to the CSST UV color excesses derived in this work}, we employed the Monte Carlo method (see Section~\ref{sec:conversion_mc} for details). Figure~\ref{fig:errors} presents the uncertainty distributions of the original GALEX $NUV$ color excesses and the converted CSST $NUV$ and CSST $u$ color excesses. The median propagated uncertainties of the CSST $NUV$ and CSST $u$ color excesses are approximately 0.133 mag and 0.086 mag, respectively. These uncertainties mainly originate from the measurement uncertainty of the original GALEX $NUV$ color excess (0.21 mag) and the propagation of uncertainties in \teff\ and \rv, while the contributions from uncertainties in \logg, \feh, and \ebr\ are relatively minor.

\begin{figure}
  \centering
\includegraphics[width=1\linewidth]{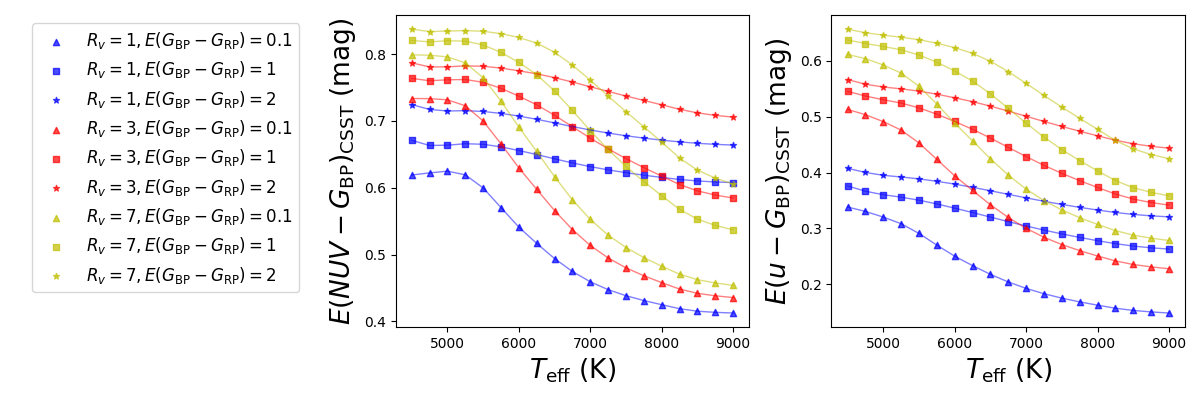}
  \caption{Variation of $E({NUV}-G_{\rm BP})_{\rm CSST}$ (left) and $E(u-G_{\rm BP})_{\rm CSST}$ (right) with effective temperature \teff, for different values of \rv\ (1, 3, 7) and \ebr\ (0.1, 1, 2 mag), with $E({NUV}-G_{\rm BP})_{\rm GALEX}$ fixed at 1 mag, \feh=0 and \logg=4. Different colors indicate different \rv, and different marker symbols indicate different \ebr, as shown in the legend.}
  \label{fig:dependence}
\end{figure}

To further investigate the influence of different parameters on the CSST UV color excess, we fixed $E({NUV}-G_{\rm BP})_{\rm{GALEX}} = 1$ mag, \feh=0, \logg=4 and examined the effects of varying \teff, \rv, and \ebr\ on the conversion results. Figure~\ref{fig:dependence} presents $E({NUV}-G_{\rm BP})_{\rm CSST}$ (left panel) and $E(u-G_{\rm BP})_{\rm CSST}$ (right panel) as functions of effective temperature \teff\ for different values of \rv\ (1, 3, and 7) and \ebr\ (0.1, 1, and 2 mag). The UV color excesses in both CSST bands show an overall decrease with increasing \teff. As \teff\ increases from 4500 K to 9000 K, the $NUV$ and $u$ band color excesses can decrease by up to approximately 0.35 mag and 0.3 mag, respectively. This temperature dependence is more pronounced at larger \rv\ or smaller \ebr, indicating that the conversion results are more sensitive to temperature variations under these conditions. Overall, the color excesses in both bands tend to increase with increasing \rv, with changes reaching approximately 0.2 mag and 0.25 mag in $NUV$ and $u$, respectively. With increasing \ebr, the color excesses in both bands increase by up to approximately 0.27 mag and 0.22 mag, respectively. Stronger line-of-sight extinction leads to more pronounced spectral reddening and thus a more significant effective wavelength shift. In summary, the effective temperature, the total-to-selective extinction ratio, and the line-of-sight extinction level all have non-negligible effects on the conversion of CSST UV color excesses. The joint effects of stellar parameters and extinction characteristics must be taken into account when converting GALEX $NUV$ color excesses to the CSST UV bands.

{The above color-excess estimates use measured GALEX $NUV$ color excesses and the UV-constrained $R_{\rm V}$ information provided by \citet{Yang2025} as their observational basis. The partial overlap between the GALEX and CSST $NUV$ passbands allows the measured UV reddening to constrain the conversion, reducing reliance on optical-to-UV extrapolation. GALEX $NUV$ color excesses also provide supplementary UV information for estimating CSST $u$ color excesses. In addition to propagation of the input uncertainties discussed above, the conversion depends on the adopted UV extinction-curve shape, including the strength of the 2175~\AA\ bump. Within our conversion framework, we used F99 as the reference, held other inputs fixed, and varied only the FM90 bump-strength parameter $c_3$ \citep{Fitzpatrick1990}. Over the tested range, the median absolute color-excess changes for each scheme in both bands were smaller than our typical propagated uncertainties. Under the adopted models, the optical-reddening-based conversion has smaller formal propagated uncertainties than the GALEX-based conversion. This does not directly imply higher actual predictive accuracy; comparing the accuracy of the two methods requires future CSST observations.}

\subsubsection{Color-excess Maps of CSST}

\begin{figure}
 \centering
  \includegraphics[width=0.695\linewidth]{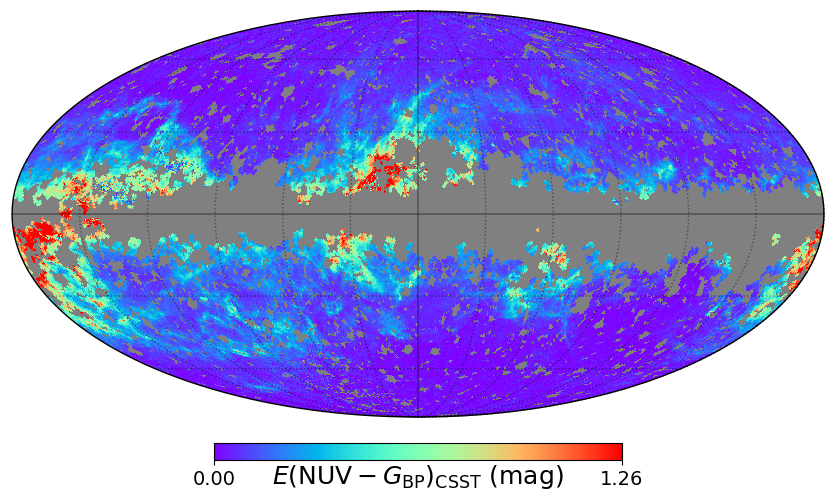}\par
  \includegraphics[width=0.695\linewidth]{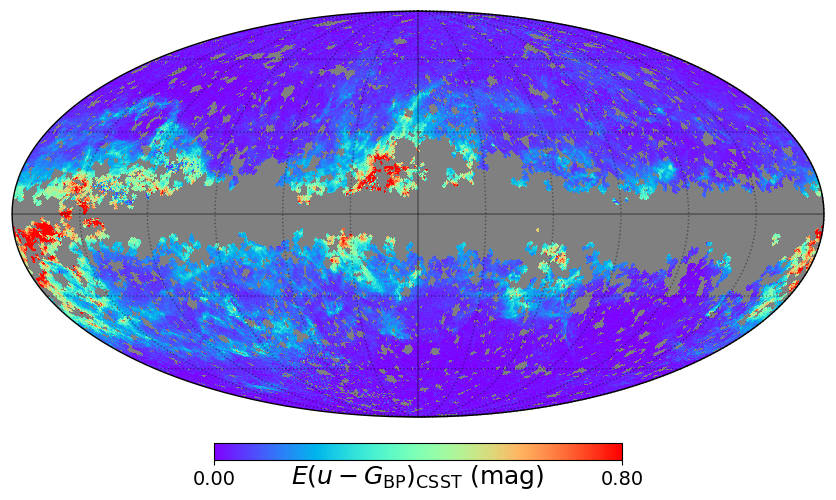}\par
  \includegraphics[width=0.695\linewidth]{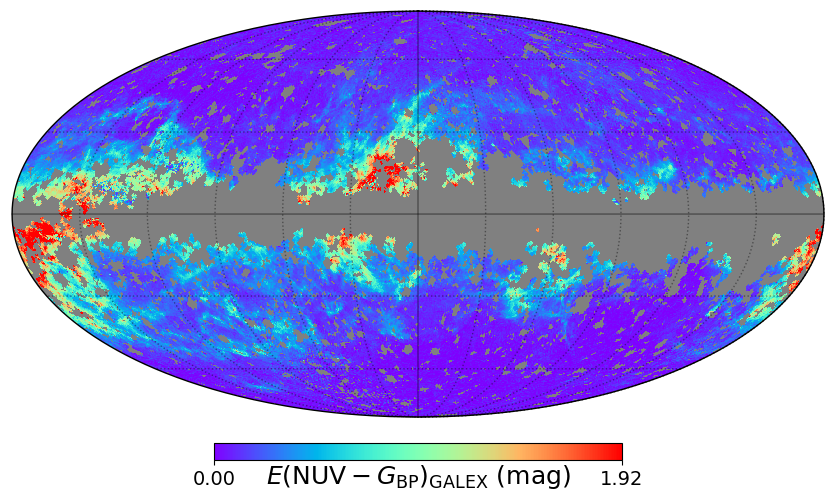}
  \caption{All-sky two-dimensional color-excess maps with $N_{\rm side}=128$, corresponding to a resolution of approximately $0.458^\circ$. From top to bottom, the panels show the color-excess maps for $E({NUV}-G_{\rm BP})_{\rm CSST}$, $E(u-G_{\rm BP})_{\rm CSST}$, and $E({NUV}-G_{\rm BP})_{\rm GALEX}$. The color represents the median color excess within each HEALPix pixel, with negative values set to zero. Blank pixels indicate regions with fewer than three stars.}
  \label{fig:maps}
\end{figure}

To better visualize the CSST UV color excess results obtained in this work, we constructed all-sky two-dimensional UV color-excess maps using the HEALPix pixelation scheme ($N_{\rm side}=128$, corresponding to a resolution of approximately $0.458^\circ$). For each HEALPix pixel, we adopted the median color excess of stars within that pixel as the representative color-excess value for that direction, and set any negative median values to zero. Figure~\ref{fig:maps} presents the all-sky color-excess maps based on the CSST $NUV$ and CSST $u$ bands, along with the GALEX $NUV$ color-excess map based on the data from \citet{Yang2025} for comparison. The color-excess maps for both CSST bands clearly reveal the large-scale structure of interstellar dust in the Milky Way.

\begin{figure}
 \centering
   \includegraphics[width=1\linewidth]{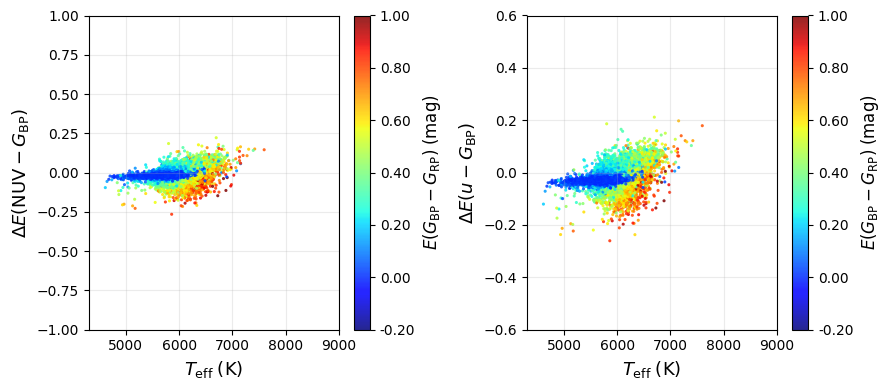}
  \caption{Pixel-by-pixel color excess differences between the CSST and GALEX UV color-excess maps, defined as $\Delta E({NUV}-G_{\rm BP}) = 0.66 \times E({NUV}-G_{\rm BP})_{\rm GALEX} - 0.02 - E({NUV}-G_{\rm BP})_{\rm CSST}$ and $\Delta E(u-G_{\rm BP}) = 0.42 \times E({NUV}-G_{\rm BP})_{\rm GALEX} - 0.03 - E(u-G_{\rm BP})_{\rm CSST}$, as functions of the median effective temperature \teff\ and median color excess $E(G_{\rm BP}-G_{\rm RP})$ of stars within each HEALPix pixel. The color bar indicates the median $E(G_{\rm BP}-G_{\rm RP})$ of each pixel.}
  \label{fig:difference}
\end{figure}

Figure~\ref{fig:difference} presents the pixel-by-pixel color excess differences between the linearly converted GALEX-based and CSST UV color-excess maps as a function of effective temperature. The color excess differences are defined as $\Delta E({NUV}-G_{\rm BP}) = 0.66 \times E({NUV}-G_{\rm BP})_{\rm{GALEX}} - 0.02 - E({NUV}-G_{\rm BP})_{\rm{CSST}}$ and $\Delta E(u-G_{\rm BP}) = 0.42 \times E({NUV}-G_{\rm BP})_{\rm{GALEX}} - 0.03 - E(u-G_{\rm BP})_{\rm{CSST}}$. The residual distributions in both bands vary with effective temperature and optical color excess. At comparable effective temperatures, pixels with higher optical color excesses tend to have lower residuals than those with intermediate optical color excesses. It is worth noting that temperature and $E(G_{\rm BP}-G_{\rm RP})$ are strongly correlated: higher temperatures are generally associated with larger $E(G_{\rm BP}-G_{\rm RP})$, and both contribute to the effective wavelength shift. These results demonstrate that the effective wavelength shift introduces a non-negligible systematic difference between the linearly converted and source-dependent CSST UV color-excess maps, further highlighting the necessity of accounting for this effect when constructing CSST-specific UV color-excess maps from GALEX data.

\section{Summary}\label{sec:summary}

In this study, we have {established ultraviolet color-excess conversion relations from the GALEX $NUV$ band to the $NUV$ and $u$ bands of the China Space Station Telescope (CSST), providing preliminary color-excess estimates prior to CSST observations}. Our work is based on the GALEX near-ultraviolet color excess dataset from \citet{Yang2025}. Unlike purely simulated approaches, these observed data {provide empirical UV reddening constraints for the sampled stellar sightlines}. Furthermore, instead of treating the {color-excess conversion coefficient} as a fixed constant, we derive it as a dynamic quantity that explicitly depends on stellar parameters and line-of-sight extinction, thereby accounting for the effective wavelength shift in broadband photometry.

We characterized the effective wavelength variations of the three UV bands: the GALEX $NUV$ and CSST $NUV$ bands show a strong dependence on effective temperature, with variations of 200--400 \AA, while the CSST $u$ band exhibits a smaller variation amplitude of 50--100 \AA\ and a non-monotonic temperature dependence. The derived color excess ratios $k_{NUV}$ and $k_u$ decrease with increasing effective temperature, ranging approximately 0.40--0.80 and 0.20--0.60, respectively, and increase with increasing extinction. Using these dynamic ratios, we converted the GALEX $NUV$ color excess data into CSST $NUV$ and $u$ band UV color excesses for 11,158,600 stellar records, with typical propagated uncertainties of 0.133 mag and 0.086 mag for the two bands, respectively. Based on these results, we constructed two-dimensional UV color-excess maps for the CSST $NUV$ and $u$ bands. {These results provide preliminary UV extinction information for GALEX-matched sources prior to CSST observations and can serve as an external reference for comparison with future CSST-derived extinction measurements.}

\section*{Acknowledgments}
This work is partially supported by the National Natural Science Foundation of China No. 12203016 and 12573026, the Natural Science Foundation of Hebei Province No. A2022205018, the Science Research Project of the Hebei Provincial Department of Education No. BJ2026095 and No. CYZD2026002, the Innovation and Entrepreneurship Training Program for College Students of Hebei Normal University No. 202510094027 and No. 202610094025. W.Y.C. acknowledges support from the China Manned Space (CMS) Program research project. M.X.S. acknowledges support from the Postdoctoral Research Station in Physics at Hebei Normal University.

\bibliographystyle{raa}
\bibliography{ms2026-0493}

\end{document}